\documentclass[conference]{IEEEtran}
\IEEEoverridecommandlockouts
\usepackage{cite}
\usepackage{amsmath,amssymb,amsfonts}
\usepackage{algorithmic}
\usepackage{graphicx}
\usepackage{textcomp}
\usepackage{xcolor}
\usepackage{hyperref}
\usepackage{booktabs}

\usepackage[a4paper, total={184mm,239mm}]{geometry}
\def\BibTeX{{\rm B\kern-.05em{\sc i\kern-.025em b}\kern-.08em
    T\kern-.1667em\lower.7ex\hbox{E}\kern-.125emX}}
\begin{document}

\title{\huge OpticSense: Optical Compressive Encoding for \\ Efficient Visual Sensing
\thanks{This work is supported in part by NSF grants OAC-2514071 and SSF-2552091.}
\vskip -0.4cm
}

\author{
\IEEEauthorblockN{Yiwen Liang, Weidong Cao*}
\IEEEauthorblockA{
\textit{Department of ECE, The George Washington University},
Washington, D.C., USA\\
\{yiwen.liang, weidong.cao\}@gwu.edu; *: correspondence
}
}
\IEEEaftertitletext{\vspace{-0.6cm}}


\maketitle

\begin{abstract}

Modern visual systems often acquire complete, high-fidelity images despite machine vision requiring only task-relevant information, leading to substantial energy and bandwidth overheads in sensor readout, conversion, and communication.
We present \textbf{OpticSense}, an optical-electronic co-designed sensing architecture that reduces visual information at the source by jointly optimizing the \emph{optics-sensor-backend} pipeline. OpticSense employs a passive optical encoder to compress incoherent scene information \emph{before photodetection}, enabling the sensor to acquire only compact encoded measurements. A modified 4T active-pixel sensor supports selective exposure and photocharge integration with minimal hardware overhead, while a lightweight digital adapter maps encoded measurements to diverse vision backbones. An end-to-end framework jointly optimizes optical encoding, sensor acquisition, and digital adaptation under physical constraints. The optical encoder can remain fixed across datasets and tasks, enabling digital adaptation to evolving AI models without redesigning the sensing hardware. 
Across evaluations, OpticSense reduces electronic sensor data by 20$\times$, achieving 96\% sensing front-end energy savings compared to conventional high-fidelity acquisition with comparable task accuracy.
OpticSense establishes a new sensing paradigm that pushes information reduction from electronics into optics for efficient machine vision.

\end{abstract}


\section{Introduction}
\label{sec:intro}

Visual sensing bridges the physical and cyber worlds, providing environmental information for cognitive applications ranging from classification and detection to robotics, autonomous navigation, and vision-language understanding~\cite{krizhevsky2012imagenet, grigorescu2020survey, janai2020computer, geiger2013vision, karakostas2024real, zhang2024vision}.
The growing use of visual data by AI is reshaping sensing requirements: while conventional pipelines prioritize complete, high-fidelity images for human viewing, machine vision primarily requires task-relevant information~\cite{baek2025edge}.
This mismatch creates substantial inefficiency: full pixel signals undergo exposure, analog-to-digital conversion (ADC), buffering, and transmission, consuming energy and bandwidth even when much of the acquired information contributes little to downstream tasks.
It is therefore desirable to make sensing an integral part of the information-processing pipeline rather than an isolated stage for producing high-quality digital images.

Recently, in-sensor processing pursues this goal by integrating early vision-model layers or compression modules into sensors.
By extracting compact features instead of raw pixels through analog-domain computation, these approaches can substantially reduce front-end energy~\cite{xu2021senputing, 11776292, hou2025seal, likamwa2016redeye, 11132931, ma2023leca, liang2025lorasense}.
However, information reduction still occurs only \emph{after} incident light is converted into electrical signals and requires additional computation and storage circuitry, incurring area and energy overheads.
Passive optical computing offers an opportunity to move information processing further upstream by manipulating light during propagation, \textit{before} photodetection~\cite{cui2025spectral}.
Despite its efficiency potential, existing approaches~\cite{lin2018all, boloor2025privateeye, li2023lightridge, mengu2019analysis, li2022physics} largely rely on coherent illumination and implement computation as part or all of specific vision models, rather than supporting general visual acquisition under natural incoherent illumination.
This motivates a fundamental question: \textit{can sensing costs for general machine vision be reduced at the source by jointly exploring the design space from optics to electronics?}

In this work, we present \textbf{OpticSense}, an optical-electronic co-designed sensing architecture that transforms the conventional sensor-backend pipeline into a jointly optimized \emph{optics-sensor-backend} system.
OpticSense employs a passive optical encoder to compress incoherent scene information \emph{before photodetection}, allowing the sensor to acquire only a compact set of encoded measurements and eliminating unnecessary electronic readout, conversion, and communication.
In the electronic domain, OpticSense augments a conventional 4T active-pixel sensor with a controlled photodiode-reset (PD-rst) transistor that enables selective exposure and photocharge integration with minimal area overhead.
A lightweight digital adapter on the host AI processor maps the encoded measurements to representations compatible with diverse vision backbones.
An end-to-end framework jointly optimizes the optical encoder, sensor acquisition, digital adapter, and downstream objectives under physical optical and electronic constraints.
Importantly, the optimized optical encoder can remain fixed across datasets and tasks while adaptation occurs digitally, decoupling sensing hardware from evolving AI models.
Our main contributions are:

\begin{itemize}
\item \textbf{Optics-sensor-backend sensing architecture.} 
We introduce an optical-electronic co-designed sensing architecture that moves task-aware information mixing before photodetection through passive incoherent optics, coupled with reduced active-pixel acquisition and
lightweight digital adaptation on a host AI processor.

\item \textbf{Physically constrained stage-wise optimization framework.}
We develop a physically constrained optimization framework that jointly coordinates optical encoding, sensor acquisition, and lightweight digital adaptation while retaining compatibility with conventional vision backbones.

\item \textbf{Substantial sensing-efficiency improvement.}
OpticSense reduces digitized sensor data by $20\times$ and sensing front-end energy by 96\%, while maintaining task accuracy comparable to conventional full-resolution acquisition.

\item \textbf{Reusable optical sensing front end.}
We demonstrate that the same sensing front-end can be reused across different datasets, vision backbones, and
tasks, with adaptation performed only in the backend.


\end{itemize}

\section{Background and Related Work}
\label{sec:bg}

\subsection{Visual Sensing Pipelines}
\label{sec:VSP}

\begin{figure}[!t]
  \centering
\includegraphics[width=1.0\columnwidth]{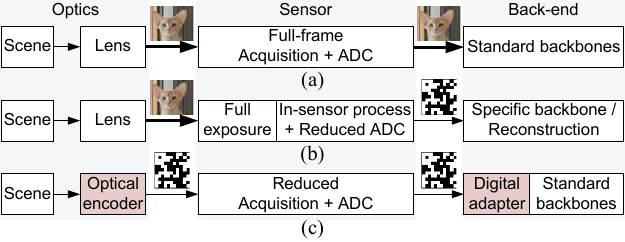}
 \vskip -12pt
\caption{(a) Conventional sensing pipeline. (b) In-sensor processing pipeline. (c) OpticSense sensing pipeline.}
\label{fig:BG}
 \vskip -15pt
\end{figure}

In today's intelligent vision systems, the front-end image sensor typically captures complete, high-fidelity image frames and streams them to downstream processors for subsequent visual processing~\cite{scott2023trends}.
This conventional \textit{capture-then-transmit} pipeline (Fig.~\ref{fig:BG}(a)) converts incident light into electrical signals, digitizes them through analog-to-digital converters (ADCs), and buffers and transmits the resulting dense image data.
These operations incur substantial energy costs: ADCs and output buffers can account for up to 69\% of total sensor power~\cite{ma2023leca}, while off-sensor communication (e.g., MIPI CSI-2) can consume up to 100 pJ/Byte.

To address this bottleneck, near-data computing places computation where
data resides, from compute-in-memory accelerators operating inside the
memory array~\cite{yi2025hybrid,11845739} to in-sensor processing that moves
computation closer to acquisition (Fig.~\ref{fig:BG}(b)).
Early approaches embed initial layers of a vision backbone within the sensor to extract task-relevant features, reducing ADC activity and data movement~\cite{8197364, xu2021senputing, kim2020chip, hou2025seal, likamwa2016redeye}.
However, such designs are often tightly coupled to specific backbones.
More recent approaches improve flexibility by employing lightweight learned encoders that produce compact representations for downstream models~\cite{ma2023leca, liang2025lorasense}.
Nevertheless, information reduction still occurs \emph{after photodetection} and requires additional electronic computation, storage, and control circuitry, introducing area and energy overheads.
Thus, optical propagation, i.e., the earliest transformation of scene information, remains largely unexplored as a design dimension for reducing acquisition cost.

OpticSense exploits this opportunity by moving information encoding \emph{before photodetection} and coupling it with reduced electronic acquisition (Fig.~\ref{fig:BG}(c)).
Instead of acquiring a dense image, the sensor captures a compact set of optically encoded measurements.
This expands the conventional sensor-backend pipeline into a co-designed \emph{optics-sensor-backend} architecture, enabling information reduction across the entire sensing stack.

\subsection{Optical Information Processing}
\label{sec:OC}

Optical propagation provides a physical substrate for manipulating information before photoelectronic conversion.
Passive optical elements modulate the amplitude, phase, or spectrum of incident light, while diffraction and interference transform this information without active electronic computation along the propagation path~\cite{goodman1969introduction}.
A fundamental distinction is illumination coherence.
For coherent fields, stable phase relationships generate interference terms in measured intensity; for incoherent fields, independently fluctuating phases cause these cross terms to vanish under detector integration.
Much of optical computing exploits coherent illumination to implement neural-network or linear-algebra operations using photonic circuits or diffractive layers~\cite{lin2018all, boloor2025privateeye, li2023lightridge, mengu2019analysis, li2022physics}.
In these systems, optics primarily acts as a computational substrate, i.e., effectively an \textit{optical AI accelerator} replacing electronic computation, and relies on deliberately generated or encoded coherent inputs.
In contrast, passive imaging of naturally illuminated scenes often operates under spatially incoherent light, making incoherent optical processing more relevant to practical visual sensing.

Prior work has explored learned or coded optics under incoherent illumination for privacy-preserving imaging~\cite{hinojosa2021learning, kravets2021compressive}, optical feature extraction, and neural-network inference~\cite{peng2026optical,cui2025spectral}.
These studies demonstrate that useful scene transformations can occur before or at photodetection, but largely target specialized imaging or computational objectives rather than the acquisition cost of general machine vision.
OpticSense instead treats the optical transform as an \emph{acquisition-stage design variable}: by co-designing optics, sensor acquisition, and downstream processing, it reduces the amount of information that must enter the electronic sensing pipeline in the first place.

\section{Methodology}
\label{sec:meth}

\begin{figure*}[!t]
  \centering
\includegraphics[width=1.0\linewidth]{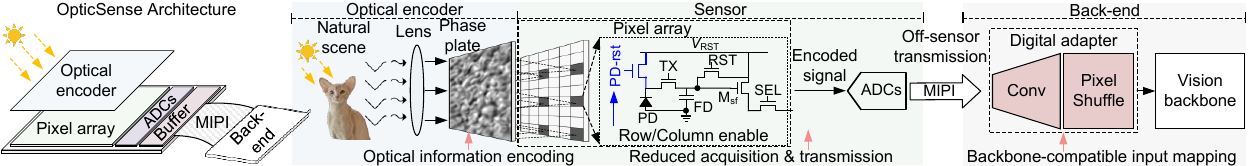}
 \vskip -10pt
\caption{Overview of OpticSense.
A passive optical encoder mixes scene information before photodetection, a stride active-pixel pattern acquires a reduced set of measurements, and a lightweight digital adapter maps the compact measurements to a dense
representation compatible with standard vision backbones.}
\label{fig:fr}
 \vskip -15pt
\end{figure*}

\subsection{OpticSense Architecture Overview}
\label{sec:overview}

Unlike conventional sensing, which acquires a dense image before compression, OpticSense extends information reduction into the optical domain by mixing scene information \emph{before photoelectric conversion}.
As illustrated in Fig.~\ref{fig:fr}, a passive optical encoder redistributes scene information across the sensor plane, while the pixel array selectively acquires only a reduced set of encoded measurements.

Let $\mathbf{x}$ denote the discretized intensity distribution of spatially incoherent scene light.
During acquisition, incident light first passes through an optical encoder $\mathcal{E}_{\theta}$, which is co-optimized with a regular stride-$s$ sensor acquisition pattern so that each designated measurement encodes a task-optimized mixture of spatial scene information, producing
$\mathbf{v}=\mathcal{E}_{\theta}(\mathbf{x})$.
The sensor then photoelectrically converts and digitizes only these locations with $b$-bit precision, retaining $1/s^2$ of the full-resolution measurements.
We denote this acquisition process as $\mathcal{A}_{s,b}$.
The two stages play complementary roles: $\mathcal{E}_{\theta}$ optically redistributes scene information before photodetection, whereas $\mathcal{A}_{s,b}$ selectively converts and digitizes the resulting measurements.
With minimal pixel-level circuit augmentation (only one additional transistor per pixel), OpticSense enables gated acquisition of the designated locations, directly reducing pixel readouts, ADC conversions, buffering, and off-sensor communication.
After the compact digital measurements are delivered to the backend host AI processor for downstream inference, a lightweight digital adapter $\mathcal{D}$ maps them into a representation compatible with diverse downstream vision models $\mathcal{M}$.
The complete sensing pipeline and inference are expressed as
\begin{equation}
\hat{\mathbf{t}}
=
\mathcal{M}\!\left(
\mathcal{D}\!\left(
\mathcal{A}_{s,b}\!\left(
\mathcal{E}_{\theta}(\mathbf{x})
\right)\right)\right),
\label{eq:pipeline}
\end{equation}
where $\hat{\mathbf{t}}$ denotes the task prediction.
To maintain downstream task performance under compressed acquisition, we further propose a stage-wise training procedure that jointly co-designs the optical encoder, sensor acquisition, digital adapter, and backend model (Sec.~\ref{sec:codesign}).

Overall, the \emph{optics-sensor-backend} co-design provides three key benefits.
First, \textbf{optical encoding reduces information before photodetection}, shifting compression ahead of costly electronic acquisition.
Second, \textbf{selective sensor acquisition converts optical compression into physical sensing savings} by reducing readout, ADC, buffering, and communication operations rather than merely compressing already acquired data.
Third, \textbf{digital adaptation decouples the compact sensing representation from downstream models}, enabling the same optical-sensor front end to support diverse vision architectures and tasks.
Together, these stages transform sensing from a capture-then-compress pipeline into an end-to-end information acquisition system that jointly optimizes what information is encoded, physically acquired, and consumed by machine vision.

\subsection{Optical Encoding}
\label{sec:encoder}

OpticSense uses optical encoding to redistribute scene information before photodetection, allowing each retained sensor measurement to aggregate information from a spatial neighborhood rather than from a single scene
location.
\textit{The encoder is physically realized using an imaging lens and a passive phase plate whose optimized thickness profile reshapes the system point-spread function (PSF)}.
Under spatially incoherent illumination, the optically encoded sensor-plane intensity for each color channel $c$ is modeled as
\begin{equation}
v_c
=
[\mathcal{E}_{\theta}(\mathbf{x})]_c
=
h_{\theta,c} * x_c, 
\label{eq:optical_encoding}
\end{equation}
where $x_c$ denotes the scene intensity, $h_{\theta,c}$ is the pixel-integrated incoherent PSF, $*$ denotes spatial convolution.
The PSF therefore determines how information from neighboring scene locations is mixed across the sensor plane.
To physically realize this information mixing, OpticSense controls the PSF through the thickness profile of the passive phase plate. 
Let $t_{\theta}(\mathbf{u})$ denote its optimized thickness at plate coordinate $\mathbf{u}$.
At wavelength $\lambda$, the thickness induces the phase delay
\begin{equation}
\varphi_{\theta}(\mathbf{u};\lambda)
=
({2\pi})/({\lambda})\cdot
[n(\lambda)-1]
t_{\theta}(\mathbf{u}),
\label{eq:phase_delay}
\end{equation}
where $n(\lambda)$ is the wavelength-dependent refractive index of the phase-plate material.
The same physical thickness profile is shared across wavelengths, yielding wavelength-dependent yet physically coupled responses for the RGB channels.
Under the thin-element scalar model, the lens and phase plate jointly modulate the optical field, which then propagates to the sensor plane.
For channel $c$, the resulting continuous intensity PSF is
\begin{equation}
\tilde{h}_{\theta,c}(\boldsymbol{\xi})
=
\tau
\left|
\mathcal{P}_{\lambda_c,d}
\left\{
A(\mathbf{u})
e^{j[
\varphi_{\mathrm{lens}}(\mathbf{u};\lambda_c)
+
\varphi_{\theta}(\mathbf{u};\lambda_c)]}
\right\}
(\boldsymbol{\xi})
\right|^2 ,
\label{eq:continuous_psf}
\end{equation}
where $\varphi_{\mathrm{lens}}(\mathbf{u};\lambda)
=-\pi\|\mathbf{u}\|_2^2/(\lambda f)$ denotes the standard paraxial thin-lens phase with focal length $f$,
$A(\mathbf{u})$ is the aperture function,
$\mathcal{P}_{\lambda_c,d}$ denotes propagation over distance $d$ at wavelength $\lambda_c$ using the angular-spectrum method,
$\boldsymbol{\xi}$ is the sensor-plane coordinate, and $\tau$ represents the fixed optical transmission.
At the sensor plane, the continuous intensity is spatially integrated over the photosensitive area of each pixel, yielding the discrete PSF
\begin{equation}
h_{\theta,c}[i,j]
=
\int_{\Omega_{i,j}}
\tilde{h}_{\theta,c}(\boldsymbol{\xi})
\,d\boldsymbol{\xi},
\label{eq:pixel_psf}
\end{equation}
where $\Omega_{i,j}$ denotes the active area of pixel $(i,j)$.
Eqs.~\eqref{eq:phase_delay}-\eqref{eq:pixel_psf} thus map the physical phase-plate geometry to the discrete optical response on the sensor pixel grid.



\subsection{Sensor Design}
\label{sec:sensor_design}

To physically realize the reduced measurement set, OpticSense augments a conventional 4T active-pixel sensor (4T-APS)~\cite{ohta2020smart} with an additional controlled photodiode-reset (PD-rst) transistor for selective exposure and photocharge integration (Fig.~\ref{fig:fr}).
For an active measurement pixel, PD-rst is released to integrate the optically encoded light, after which the accumulated charge is transferred to the floating diffusion (FD) and read out using the standard 4T sequence.
For an inactive pixel, PD-rst remains asserted to drain photocharge and prevent accumulation,
suppressing saturation and blooming while avoiding the subsequent ADC conversion.
Since the active pixel locations are co-designed with the optical encoder, once the encoder and acquisition configuration are determined, these measurement coordinates remain fixed during operation.
The PD-rst control follows a fixed regular stride-$s$ pattern generated by row- and column-enable signals, avoiding dynamic pixel selection and per-pixel mask storage while simplifying sensor-side control and synchronization with the optical encoder.
Although a physically smaller pixel array could directly match the reduced number of optical measurements, it would sacrifice sensing flexibility.
Instead, \textit{the proposed minimal circuit augmentation preserves the original sensor's full-resolution readout capability while enabling efficient encoded acquisition for machine vision}.

\subsection{Digital Adaptation}
\label{sec:digital_adapter}

Optical encoding and reduced acquisition produce compact measurements that differ from conventional images in both spatial layout and signal content.
Each measurement contains optically mixed information from multiple scene locations, whereas conventional vision backbones expect dense, spatially organized inputs.
To bridge this representation and shape mismatch, OpticSense introduces a lightweight digital adapter
$\mathcal{D}$ at the backend host AI processor that maps the acquired measurements to a backbone-compatible representation.

The adapter first applies a grouped convolution over local measurement neighborhoods to extract and reorganize the information retained by the optical front end.
The resulting responses correspond to different spatial positions within the dense output and are subsequently rearranged by PixelShuffle to recover the spatial resolution required by the downstream backbone.
To maintain a consistent response across these positions, OpticSense constrains all kernels associated with different subpixel positions within the same color channel to have the same weight sum.
Consequently, a spatially uniform measurement region produces an identical response at different output positions, preventing spatial rearrangement from amplifying position-dependent gain variation.
This constraint preserves the flexibility of the individual kernels while enforcing a physically meaningful consistency for flat regions.
The resulting dense representation preserves the standard input interface of conventional vision models and can therefore be directly processed by existing backbones without modifying their internal architectures.

\subsection{Stage-wise Optimization Procedure}
\label{sec:codesign}


OpticSense employs a three-stage optimization procedure that progressively bridges task-optimal sensing and physical implementation.
Direct end-to-end optimization is challenging because the desired task-aware encoding may not be realizable by a phase plate whose response is constrained by optical propagation and coupled across wavelengths.
We therefore first learn the \emph{ideal sensing behavior} under a fixed measurement budget, then realize this behavior with a physically constrained phase plate, and finally adapt the digital backend to the realized optics and sensor nonidealities.

\textbf{Stage 1: Ideal optical encoding.}
We first learn how scene information should be spatially mixed before imposing a specific phase-plate geometry.
OpticSense represents the ideal optical response using a learnable $k\times k$ target kernel $h_{\mathrm{k}}$, evaluated with the same stride-$s$ acquisition pattern as the physical sensor.
Following the incoherent convolution model of the physical encoder, $h_{\mathrm{k}}$ directly specifies the desired pre-photodetection spatial mixing.
To ensure compatibility with passive intensity encoding, the kernel is shared across RGB channels, constrained to be nonnegative, and normalized to a prescribed total weight $\tau_{\mathrm{k}}$:
\begin{equation}
h_{\mathrm{k}}
=
\tau_{\mathrm{k}}\cdot
{\operatorname{softplus}(\boldsymbol{\omega})}/
{\sum\nolimits_{\mathbf{u}}
\operatorname{softplus}(\omega_{\mathbf{u}})},
\label{eq:target_psf}
\end{equation}
where $\boldsymbol{\omega}$ denotes unconstrained trainable parameters.
This parameterization fixes the overall response scale while allowing the spatial distribution to adapt to the downstream task.
The target $h_{\mathrm{k}}$, digital adapter, and downstream model are jointly optimized through the complete
sensing pipeline using
\begin{equation}
\mathcal{L}_{\mathrm{S1}}
=
\mathcal{L}_{\mathrm{task}}
+
\lambda_{\mathrm{rec}}\mathcal{L}_{\mathrm{rec}},
\qquad
\mathcal{L}_{\mathrm{rec}}
=
{1}/{|\mathbf{x}|}\cdot
\left\|\mathbf{r}-\mathbf{x}\right\|_2^2 ,
\label{eq:stage1_loss}
\end{equation}
where $\mathcal{L}_{\mathrm{task}}$ denotes the downstream task loss and $\mathcal{L}_{\mathrm{rec}}$ provides auxiliary spatial supervision by encouraging the adapted representation $\mathbf{r}$ to preserve the structure of the input scene.
The reconstruction weight $\lambda_{\mathrm{rec}}$ is gradually annealed to zero, using spatial supervision to stabilize early training while making the final encoding task-driven.
Stage 1 thus produces a task-optimized target sensing response for physical realization.

\textbf{Stage 2: Physical optical realization.}
Stage 2 maps the ideal encoding onto a realizable phase plate by optimizing its thickness profile $t_{\theta}$.
For the same scene input, the learned kernel produces reference measurements $\mathbf{Y}{\mathrm{k}}$, while the phase plate produces $\mathbf{Y}{\theta}$ through its wavelength-dependent point-spread functions (PSFs).
Rather than requiring the physical PSFs to reproduce $h_{\mathrm{k}}$ element-wise, we optimize the device to match their sampled sensing behavior:
\begin{equation}
\mathcal{L}_{\mathrm{meas}}
=
{
\|\mathbf{Y}_{\theta}-\mathbf{Y}_{\mathrm{k}}\|_F^2
}/({
\|\mathbf{Y}_{\mathrm{k}}\|_F^2+\epsilon
}),
\label{eq:measurement_matching}
\end{equation}
where $\epsilon$ provides numerical stability.
This directly aligns physical optimization with the measurements consumed by the downstream pipeline.
To discourage abrupt surface transitions, we further regularize the spatial slope of the thickness profile:
\begin{equation}
\mathcal{L}_{\mathrm{S2}}
=
\mathcal{L}_{\mathrm{meas}}
+
\lambda_{\mathrm{surf}}
\frac{1}{|\mathcal{N}|}
\sum_{(p,q)\in\mathcal{N}}
\left(
\frac{t_{\theta}[p]-t_{\theta}[q]}{\Delta}
\right)^2 ,
\label{eq:stage2_loss}
\end{equation}
where $\mathcal{N}$ contains adjacent surface samples within the clear aperture and $\Delta$ is their physical spacing.
Sensor noise and ADC quantization are omitted in this stage to isolate optical realization error.
After optimization, the resulting phase plate is fixed for Stage 3.

\textbf{Stage 3: Digital adaptation to the realized optics.}
Finally, we adapt the programmable backend to the realized optical front end.
The phase plate and its wavelength-dependent PSFs are fixed, while the digital adapter and downstream model are jointly fine-tuned.
The forward sensing model now incorporates photon-dependent noise, read noise, and finite-bit ADC quantization to capture practical acquisition nonidealities.
The digital components are optimized solely with the downstream objective,
$\mathcal{L}_{\mathrm{S3}}=\mathcal{L}_{\mathrm{task}}$.
Stage 3 therefore compensates for residual optical realization mismatch and sensor nonidealities entirely in the digital domain, avoiding any modification to the fabricated optical front end.

Overall, this stage-wise procedure separates \emph{what information should be optically encoded}, \emph{how that encoding can be physically realized}, and \emph{how the backend should adapt to the realized hardware}. This decomposition enables task-driven optics-sensor-backend co-design while respecting the physical constraints and nonidealities of practical sensing systems.

\section{EVALUATION}
\label{sec:eval}

\subsection{Experimental Methodology}
\label{sec:eval_methodology}

\subsubsection{Experiment Setup}

We use ImageNet~\cite{deng2009imagenet} classification with ResNet-50~\cite{he2016deep} as the source workload for optical encoding optimization and the primary accuracy-energy evaluation across acquisition configurations.
Images are converted from sRGB to linear RGB, and all optical formation and sensor acquisition are simulated in the linear intensity domain.
Following Sec.~\ref{sec:codesign}, Stage~1 uses a $15\times15$ kernel with stride $s$, while the digital adapter consists of a $5\times5$ grouped convolution followed by PixelShuffle.
We set $\lambda_{\mathrm{rec}}$ and $\lambda_{\mathrm{surf}}$ to 0.1.
For physical realization, we model a single passive phase plate and simulate wavelength-dependent PSFs using TorchOptics~\cite{filipovich2024torchoptics}.
We use representative wavelengths of $\lambda_R=635\,\mathrm{nm}$, $\lambda_G=532\,\mathrm{nm}$, and $\lambda_B=450\,\mathrm{nm}$, with a $1\,\mathrm{mm}$ focal length and $96\,\mu\mathrm{m}$ circular aperture.
The phase-plate thickness is constrained to $[0,2]\,\mu\mathrm{m}$ with a constant refractive index $n=1.46$.
The modulated field is propagated to the sensor plane using the angular-spectrum method, and its intensity is integrated over each pixel's photosensitive area.
Following~\cite{tseng2021neural}, we model Poisson shot noise and Gaussian read noise after optical encoding and incorporate $b$-bit ADC quantization.
Sensing energy is estimated using the component-level model from~\cite{ma2023camj, ma2025systematic} under 65-nm CMOS technology, including exposure, ADC readout, buffering, and communication costs for each acquisition configuration.

We further evaluate whether the fixed optical front end can serve as a reusable sensing interface across model architectures and tasks.
The optical front end co-designed with ImageNet-ResNet is directly transferred to DeiT-Small~\cite{touvron2021training} for ImageNet classification, SegFormer-B1~\cite{xie2021segformer} for ADE20K~\cite{zhou2017scene} semantic segmentation, MobileCLIP-S0~\cite{vasu2024mobileclip} for COCO~\cite{lin2014microsoft} text-to-image retrieval, and ViLT-B/32~\cite{kim2021vilt} for VQAv2~\cite{goyal2017making} visual question answering.
For vision-only workloads, we fine-tune the digital adapter and downstream model while keeping the optics fixed.
For MobileCLIP-S0, we fine-tune the adapter and visual encoder, including its image projection, while freezing the text branch.
For ViLT-B/32, we freeze the shared multimodal Transformer and train only the adapter, visual input embedding, and task-specific answer head.

\begin{table}[!t]
\centering
\caption{Accuracy and energy under different configurations.}
\label{tab:compression_tradeoff}
\vspace{-8pt}

\renewcommand{\arraystretch}{0.62}

\begin{tabular*}{0.95\columnwidth}
{@{\extracolsep{\fill}}l c c c c@{}}
\toprule
Method
& CR $\uparrow$
& \shortstack{Top-1 ACC. $\uparrow$}
& Energy (pJ/pixel) $\downarrow$
& \shortstack{$E_{\text{save}}$ $\uparrow$} \\
\midrule
CNV-CIS & 1$\times$ & 76.1\% & 218.2  & 0.0\% \\
\midrule
s3-b8 & 11.25$\times$ & 75.4\% & 15.40 &  92.9\%  \\
s3-b7 & 12.86$\times$ & 75.4\% & 12.54 &  94.3\%  \\
s3-b6 & 15.00$\times$ & 75.0\% & 10.41 &  95.2\%  \\
s3-b5 & 18.00$\times$ & 73.3\% & 8.65 &  96.0\%  \\
\midrule
s4-b8 & 20.00$\times$ & 74.5\% & 8.66 &  96.0\%  \\
s4-b7 & 22.86$\times$ & 74.1\% & 7.05 &  96.8\%  \\
s4-b6 & 26.66$\times$ & 73.4\% & 5.86 &  97.3\% \\
s4-b5 & 32.00$\times$ & 71.8\% & 4.87 &  97.8\%  \\
\midrule
s5-b8 & 31.25$\times$ & 72.0\% & 5.54 &  97.5\%  \\
s5-b7 & 35.71$\times$ & 71.5\% & 4.51 &  97.9\%  \\
s5-b6 & 41.66$\times$ & 70.6\% & 3.75 &  98.3\%  \\
s5-b5 & 50.00$\times$ & 68.6\% & 3.11 &  98.6\% \\
\bottomrule
\end{tabular*}
\parbox{0.95\columnwidth}{
\vspace{2pt}
\footnotesize
\textit{Note:} Evaluation across five random-seed, Top-1 accuracy varies within $\pm 0.1$ percentage points of its mean. pJ/pixel denotes energy normalized by the number of pixels in the original full-resolution image. }
\vspace{-19pt}
\end{table}

\subsubsection{Baselines}

Existing optical neural networks primarily use optics for feature extraction or neural computation, which often cascade multiple optical layers, rather than as a general-purpose sensing interface~\cite{peng2026optical,cui2025spectral, xiang2026neural, choi2025transferable}.
Their reported results also use different datasets, models, and sensing objectives. For example, recent systems report 46.32\% Top-1 accuracy on ImageNet-100~\cite{xiang2026neural} and 59.73\% on High-10~\cite{choi2025transferable}.
These results are therefore not directly comparable in either task performance or sensing energy.
We instead compare against sensing pipelines that can be evaluated under identical acquisition budgets and downstream workloads.

Specifically, we compare OpticSense with a conventional CMOS image sensor (CNV-CIS), spatial downsampling (SD), and two learned in-sensor acquisition methods, LeCA~\cite{ma2023leca} and LoRASensE~\cite{liang2025lorasense}.
CNV-CIS provides the full-resolution reference using uniform 10-bit pixel quantization~\cite{8944068}.
SD spatially downsamples the input in the analog domain and restores the original resolution before inference.
LeCA performs task-aware compression using a learned sensor-side encoder, while LoRASensE employs low-rank sensing to reduce acquisition and sensor-side processing overhead.
We also include a \textit{fixed-optics} ablation using a randomly generated, fixed PSF under the same acquisition configuration as OpticSense; only the digital adapter and downstream model are optimized.
For all baselines, the downstream model is fine-tuned to its corresponding sensing representation for a consistent comparison.

\begin{figure}[!t]
  \centering
\includegraphics[width=0.990\columnwidth]{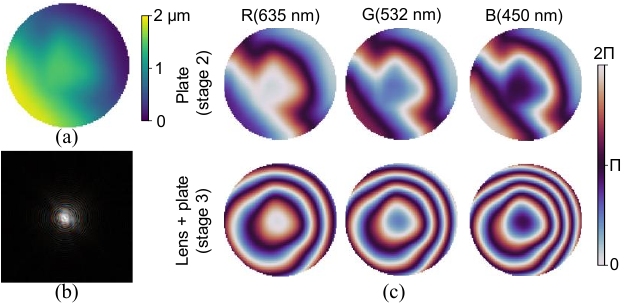}
 \vskip -12pt
\caption{Physical realization of the learned optical encoder.
(a) Phase-plate thickness optimized in Stage~2.
(b) Corresponding native-plane PSF.
(c) RGB phase modulation of the optimized phase plate (top) and the complete lens-plate optical encoder (bottom).}
\label{fig:phase}
 \vskip -18pt
\end{figure}

\subsection{Evaluation Results}

\subsubsection{Design Space Exploration}

We first examine how measurement density and ADC precision affect the accuracy-energy trade-off of OpticSense on ImageNet with ResNet-50, using $224\times224$ as the full-resolution input.
Table~\ref{tab:compression_tradeoff} summarizes the configurations with acquisition stride $s\in\{3,4,5\}$ and ADC precision $b\in\{8,7,6,5\}$.
Relative to the full-resolution 10-bit CNV-CIS baseline, the bit-wise compression ratio is $\text{CR}=10s^2/b$, while $E_{\mathrm{save}}$ denotes the relative sensing-energy saving.
As shown in Table~\ref{tab:compression_tradeoff}, increasing CR progressively lowers sensing energy at the cost of task accuracy.
In particular, the s4-b8 configuration provides a representative balance, achieving $20\times$ compression and $96.0\%$ sensing energy saving with only a modest accuracy degradation, and is therefore used in subsequent evaluations.
Fig.~\ref{fig:phase} further visualizes its physical optical realization,
including the optimized phase-plate thickness, the resulting native-plane
PSF, and the wavelength-dependent RGB phase profiles of the plate and the
complete lens-plate encoder.
Across the three-stage optimization, the ideal target response achieves 75.5\% Top-1 accuracy (Stage~1); mapping it to the physical phase plate reduces accuracy to 72.7\%, while Stage~3 digital adaptation recovers performance to 74.5\%.
These results show that the physical optical realization preserves most of the task-relevant sensing behavior learned in Stage~1, while the backend compensates for the remaining optical mismatch.
The sensor front-end energy reduction stems from passive optical mixing followed by reduced active-pixel acquisition, which decreases the electronic activity required for sensing and data movement.


\begin{table}[!t]
\centering
\caption{Comparison with baselines on ImageNet/ResNet-50.}
\label{tab:baseline_comparison}
\vspace{-8pt}

\renewcommand{\arraystretch}{0.7}

\begin{tabular*}{0.96\columnwidth}
{@{\extracolsep{\fill}}l c c c c@{}}
\toprule
Method
& CR $\uparrow$
& Top-1 $\uparrow$
& \shortstack{Energy $\downarrow$}
& $E_{\mathrm{save}}$ $\uparrow$ \\
\midrule
LeCA
& 8$\times$ & 74.2\% & 36.40 & 83.3\% \\
Fixed-optics
& 20$\times$ & 70.1\% & 8.66 & 96.0\% \\
SD
& 20$\times$ & 71.7\% & 21.84 & 90.0\% \\
LoRASensE (Acc.)
& 16.6$\times$ & 74.6\% & 25.38 & 88.4\% \\
LoRASensE (Ene.)
& 333.3$\times$ & 42.7\% & 14.67 & 93.3\% \\
\midrule
\textbf{OpticSense (s4-b8)}
& \textbf{20$\times$}
& \textbf{74.5\%}
& \textbf{8.66}
& \textbf{96.0\%} \\
\bottomrule
\end{tabular*}

\vspace{-8pt}
\end{table}

\begin{figure}[!t]
  \centering
\includegraphics[width=0.96\columnwidth]{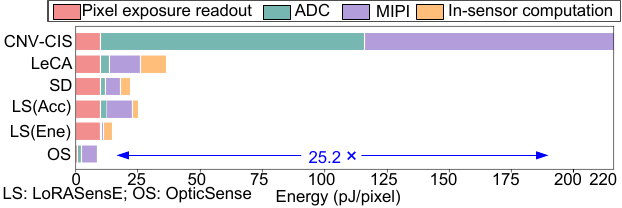}
 \vskip -11pt
\caption{Energy comparison against baselines.}
\label{fig:energy_comparison}
 \vskip -18pt
\end{figure}

\subsubsection{Comparison with Baselines}

We compare OpticSense using the representative s4-b8 configuration against the baselines described in Sec.~\ref{sec:eval_methodology}.
To isolate the benefit of task-guided optical encoding, SD and fixed-optics use the same configuration as OpticSense, but SD still reads out the full pixel array.
For learned in-sensor acquisition, we include the energy-oriented operating point of LeCA and both accuracy- and energy-oriented configurations of LoRASensE.
As shown in Table~\ref{tab:baseline_comparison}, OpticSense provides a favorable accuracy-energy trade-off.
At the same CR, it maintains higher accuracy than SD and fixed-optics, demonstrating the benefit of task-guided optical mixing.
It also achieves comparable accuracy to LeCA and LoRASensE while consuming substantially less sensing energy.
As further illustrated in Fig.~\ref{fig:energy_comparison}, this advantage comes from performing information mixing passively in optics and allowing only the designated measurements to proceed through sensor exposure readout, and digitization.
In contrast, electronic in-sensor encoders retain full-array pixel exposure and introduce analog computation and storage overheads.
Consequently, even the highly compressed $333.3\times$ LoRASensE configuration remains above OpticSense in sensing energy.
OpticSense also introduces limited additional hardware and backend computation.
At the sensor, the pixel-level modification is limited to one additional PD-rst transistor, representing a substantially smaller hardware augmentation than the processing-elements and SRAM arrays required by in-sensor processors.
At the backend, the grouped-convolution adapter requires only 0.0038~GMAC/image.
This cost is comparable to the lightweight LoRASensE decompressor
(0.001-0.0039~GMAC/image) and orders of magnitude below the
decoder used by LeCA (28~GMAC/image).


\subsubsection{Generalization Across Tasks and Models}
Using the fixed optical front end optimized from ImageNet with ResNet-50, we evaluate its transferability under the $s=4$, $b=8$ setting.
Both the phase plate parameters and acquisition settings remain unchanged across all downstream workloads, while only the downstream digital components are adapted.
Table~\ref{tab:generalization} summarizes the results across different vision workloads.
The same optical front end maintains comparable task performance when transferred to new models and unseen datasets and tasks.
This indicates that the learned optical encoding preserves reusable visual information rather than being tightly specialized to a particular backbone or downstream objective.
Such generalization enables a practical separation between the fixed sensing hardware and evolving AI workloads: once fabricated, the same passive optical front end can be reused across different machine-vision applications, with task-specific adaptation performed entirely in the programmable digital domain.

\begin{table}[!t]
\centering
\caption{Generalization of the fixed OpticSense optical front end.}
\label{tab:generalization}
\vspace{-8pt}

\renewcommand{\arraystretch}{0.7}

\begin{tabular*}{0.97\columnwidth}
{@{\extracolsep{\fill}}l c c c@{}}
\toprule
Workload
& Metric
& CNV-CIS
& OpticSense \\
\midrule

ImageNet / DeiT-Small
& Top-1 Acc. $\uparrow$
& 79.8\%
& 77.2\% \\

ADE20K / SegFormer-B1
& mIoU $\uparrow$
& 42.0\%
& 39.3\% \\

COCO / MobileCLIP-S0
& R@1 $\uparrow$
& 40.1\%
& 37.8\% \\

VQAv2 / ViLT-B/32
& Acc. $\uparrow$
& 81.6\%
& 79.0\% \\

\bottomrule
\end{tabular*}

\vspace{-12pt}
\end{table}
\begin{table}[!t]
\centering
\caption{Robustness to phase-plate thickness variations.}
\label{tab:fabrication_robustness}
\vspace{-8pt}

\renewcommand{\arraystretch}{0.7}

\begin{tabular*}{0.88\columnwidth}
{@{\extracolsep{\fill}}c c c@{}}
\toprule
$\sigma_t$ (nm)
& Before Adapt. $\uparrow$
& After Adapt. $\uparrow$ \\
\midrule
10 & 73.95\% &  74.47\%  \\
25 & 73.73\% & 74.47\%  \\
50 & 73.61\% & 74.30\%  \\
100  & 73.04\% & 74.17\%  \\
\bottomrule
\end{tabular*}

\vspace{-15pt}
\end{table}





\subsubsection{Robustness to Optical and Fabrication Variations}
In practical deployment, fabrication and operating variations can perturb the realized optical response of the fixed front end~\cite{zhou2023physics}.
We first evaluate fabrication mismatch by perturbing the optimized phase plate thickness with zero-mean, spatially correlated random fields at several root-mean-square error levels ($\sigma_t$) on ImageNet/ResNet-50
under $s=4$, $b=8$.
The same physical perturbation is applied across wavelengths.
As shown in Table~\ref{tab:fabrication_robustness}, increasing fabrication variation progressively degrades task performance, while digital adaptation recovers much of the lost accuracy.
These results show that the programmable backend can compensate for moderate fabrication-induced optical mismatch without re-optimizing or replacing the physical optical front end.
We further evaluate spectral and illumination variations using direct inference without retraining.
As a stress test, jointly shifting the nominal RGB wavelengths by $\Delta\lambda\in[-100,100]$~nm results in only minor accuracy variation, with Top-1 accuracy remaining between 74.19\% and 74.49\%, indicating low sensitivity to the representative channel wavelengths.
We also vary the incident illumination by scaling the linear scene intensity by $\alpha\in\{0.5,0.7,1.4,2\}$ before optical encoding.
OpticSense maintains 73.76\% to 74.97\% Top-1 accuracy for $0.5\leq\alpha\leq1.4$, while accuracy decreases to 63.62\% at $\alpha=2$.
Under the same $\alpha=2$ condition, CNV-CIS similarly drops to 63.83\%, indicating that the degradation under this large intensity shift is not specific to optical encoding.
Together with the fabrication-variation results, these experiments show that OpticSense maintains stable performance under moderate optical and operating variations.


\section{Conclusion}
\label{sec:conclu}

We present OpticSense, an optical-electronic co-designed sensing architecture that mixes information before photodetection through passive incoherent optics. It reduces digitized sensor data by $20\times$ and sensing front-end energy by 96\% with comparable task accuracy, and its optical front end is reusable across vision workloads. Results are simulation-based; prototype validation is left for future work.

\bibliographystyle{IEEEtran}
\bibliography{biography}

\end{document}